\documentclass[%
 aip,
 amsmath,amssymb,
reprint, onecolumn 
]{revtex4-1}

\usepackage{graphicx}
\usepackage{dcolumn}
\usepackage{bm}

\usepackage[utf8]{inputenc}
\usepackage[T1]{fontenc}
\usepackage{mathptmx}
\usepackage{etoolbox}
\usepackage{xcolor}
\usepackage{enumitem}

\usepackage{tikz-cd}
\usepackage{quiver}
\usepackage{physics}
\usepackage{wrapfig}
\usepackage{caption}
\usepackage{subcaption}
\usepackage{amsthm}
\usepackage{amsmath}
\usepackage{yhmath}
\usepackage{amssymb}
\usepackage{hyperref}
\usepackage{amsfonts}
\usepackage{dsfont}
\hypersetup{
    colorlinks=true,
    linkcolor=blue, 
    filecolor=magenta,      
    urlcolor=cyan,
    pdftitle={Overleaf Example},
    pdfpagemode=FullScreen,
    }

\usepackage{mathtools}
\usepackage{xcolor}

\newtheorem{theorem}{Theorem}[section]

\newtheorem{corollary}{Corollary}[theorem]
\newtheorem{lemma}[theorem]{Lemma}
\newtheorem{definition}{Definition}[section]

\newcommand{\supp}{\text{supp }}

\newcommand{\R}{\mathbb{R}}

\newcommand{\N}{\mathbb{N}}

\makeatletter
\def\@email#1#2{%
 \endgroup
 \patchcmd{\titleblock@produce}
  {\frontmatter@RRAPformat}
  {\frontmatter@RRAPformat{\produce@RRAP{*#1\href{mailto:#2}{#2}}}\frontmatter@RRAPformat}
  {}{}
}%
\makeatother
\begin{document}

\preprint{AIP/123-QED}

\title{Tame distributions and iterative solutions to quantum master equations}
\author{Rohan Wassink}
\email{rohan.wassink@yale.edu}
 \affiliation{Department of Physics, Yale University, New Haven, Connecticut, 06520,USA.}
 \affiliation{Department of Mathematics, Yale University, New Haven, Connecticut, 06520,USA.}
\author{Maicol A. Ochoa}%
 \email{maicol@umd.edu}
 \affiliation{Department of Physics, University of Maryland, College Park, Maryland 20742, USA}
\affiliation{Institute for Physical Science \& Technology, University of Maryland, College Park, Maryland 20742, USA
}%


\date{\today}

\begin{abstract}
This work introduces the concept of tame distributions to investigate the generic solution of a series of quantum master equations for a weakly damped open quantum system. The analysis utilizes a dynamical representation based on the Born-Markov approximation, incorporating the time-dependent Hamiltonian into the operator that defines the interaction representation. Because the resulting differential equation is self-consistent, the solution is formulated as the limit of a series generated by iteratively applying the equation. For harmonically driven systems, this approach produces a differential equation containing terms proportional to the Dirac delta distribution, resulting in only trivial solutions. Alternatively, the system is reconsidered under the assumption of broadened harmonic driving, which eliminates the Dirac distribution from the dynamical equation. In this context, the iterative solution is well-defined and, exclusively in genuinely Markovian cases, coincides with the form suggested by an exponential operator and the semigroup structure. In general, the iterative solution rapidly diverges from the solution obtained by applying the exponential operator to the initial condition.
\end{abstract}

\maketitle

\section{Introduction}
 Quantum master equations provide a dynamical representation of the density matrix of open systems, with varying levels of reduction\cite{campaioli2024quantum,nathan2020universal,nakajima1958quantum,sarlette2017deterministic,zwanzig1960ensemble}. The Markov and Born assumptions often yield Markovian processes, which are traditionally represented by a semigroup of dynamical maps\cite{gorini1976completely,vacchini2002quantum,alicki2007quantum,lindblad1976generators,fagnola2019mathematical,manzano2020short}. In this case, the exponential representation of the semigroup elements induced by a time-independent generator provides a simple characterization of the transient and stationary states\cite{breuer}. However,  the Born-Markov approximation does not always hold\cite{vadimov2021validity, kaplanek2023effective}, for instance, in the case of weakly-coupled periodically driven systems that follow Floquet dynamics\cite{kohler2005driven,magazzu2017asymptotic}, and when it does, it is not sufficient to ensure that the dynamics is Markovian\cite{ochoa2022,de2017dynamics}. More generally, open quantum systems exhibit memory in their evolution\cite{barchielli2010jump}. Solutions to the associated quantum master equations are formulated in terms of time-ordered exponential operators, posing a significant challenge for the characterization of both transient and stationary states.   

In this paper, we investigate the solutions to the differential equation for the $n$-dimensional time-dependent density matrix $\rho_\varepsilon$
\begin{equation}
    \frac{d}{dt} \rho_\varepsilon(t) = -[a A + b f(t)B_\varepsilon]\rho_\varepsilon (t),  \label{eq:main}
\end{equation}
with initial condition $\rho_\varepsilon(0)= \rho_o$. Here, $a$ and $b$ are complex numbers, taken to be small relative to other system parameters in accordance with the assumptions of the Born-Markov reformulation of the Liouville equation; $A$ is an $n\times n$ real matrix; and $f(t)$ is a bounded real-valued function, defined in a time interval $[\alpha, \beta]$, describing the driving mechanism. The element $B_\varepsilon$ is an $n$-dimensional square matrix that depends on the energy parameter $\varepsilon$ in two possible forms. In the first case, $B_\varepsilon$ has at least one matrix element proportional to the Dirac's delta distribution function $\delta(\varepsilon)$, that is,
\begin{align}
    \exists i, j \; (B_\varepsilon)_{i,j} = \beta_{i,j} \delta(\varepsilon) &&\text{ case 1}.\label{eq:B1}
\end{align}
We refer to this as the monochromatic driving case. In the second case, the elements of the $B$ matrix are Gaussian functions on the energy parameter $\varepsilon$
\begin{align}
    \exists i, j \; (B_\varepsilon)_{i,j} = \frac{\beta_{i,j}}{\sqrt{2\pi \eta^2}} e^{-\frac{\varepsilon^2}{2\eta^2}} &&\text{ case 2}, \label{eq:B2}
\end{align}
 and we refer to this as the broadened case, with broadening parameter $\sigma$. More generally,$(B_\varepsilon)_{i,j}$ is proportional to a test function or an energy distribution $\phi_\eta(\varepsilon)$ with broadening parameter $\eta$. In both cases, we investigate the solutions to Eq.\ \eqref{eq:main} that result from iterative substitution of their integral form as described below. Iterative solutions capture approximate solutions to quantum master equations at arbitrary expansion orders\cite{kitajima2017expansion}. The expressions in Eqs.\ \eqref{eq:B1} and \eqref{eq:B2} suggest that the solution to the broadened case should converge as a distribution to the expected solution to the monochromatic case when the broadening factor $\sigma$ vanishes. By considering the one-dimensional case, we find that every solution to the monochromatic case is trivial, and that the limit provided by a sequence of solutions to the broadened case does not result in a non-trivial solution of the monochromatic case.  As a consequence, we investigate solutions to the differential equation with finite broadening, with the aim of characterizing closed-form expressions for the dynamical propagator. We note that the iterative solution provides a non-trivial form, which we characterize by finding upper bounds in terms of the evolution time and the equation parameters, including the matrix norms $|A|$ and $|B_\varepsilon|$, and commutation relations $[A,B_\varepsilon]$. In particular, we compare the iterative form with a simple exponential operator representative of a Markovian system and find that the solution provided by the Markovian propagator quickly deviates from that of the iterative solution, unless strong conditions in the form of $f(t)$ are imposed.  We conclude that these differential equations can only represent systems with finite broadening as defined in Eq.\ \eqref{eq:B2}.  

 The organization of the paper is as follows. In Sec. \ref{sec:mainresults} we provide a sample derivation of the differential equation in Eq.\ \eqref{eq:main}, resulting from the driving of a dissipative two-level system, and state the main results of this paper. In Sec.\ \ref{sec:case1} we consider the solutions to case 1 and introduce the set of tame distributions and the notion of product between tame distributions. Next, in Sec.\ \ref{sec:case2} we study the iterative solution to the broadened case and compare this solution with the Markovian limit case, providing upper bounds proportional to the commutator $[A, B_\varepsilon]$.  We conclude in Sec. \ref{sec:conclusions}.

\section{Formulation of the problem and main results}\label{sec:mainresults}

 In this section, we derive the generic form of the differential equation describing the dynamics of a weakly damped driven open quantum system. The formulation follows the standard perturbative approach that invokes the Born-Markov approximation, but it differs by splitting the full Hamiltonian so that the time-dependent driving is included in the interaction Hamiltonian. This approach is convenient for numerical implementations, as it allows propagation of the density matrix on a time-independent basis. However, depending on the driving form, it can incorporate dynamical terms that are proportional to generalized functions such as the Dirac delta. While distributions occur in several instances in the mathematical formulation of physical problems, giving rise to solutions in terms of Green's Functions and weak derivatives, in the case considered here, distributions act on variables different from the variable of differentiation. Specifically, we consider evolution equations in which {\sl time} is the variable of differentiation, and the {\sl energy} variable $\varepsilon$ is distributed, as in Eq.\ \ref{eq:main}.

 Following the standard approach to the dynamics of weakly damped open quantum systems\cite{breuer}, we consider solutions to the Liouville-von Neumann equation for the density matrix $\rho$
 \begin{equation}
     \label{eq:LvN}
     i\hbar\frac{d}{dt} \rho(t) = [H,\rho],
 \end{equation}
where $H$ is a Hermitian operator, the Hamiltonian defining the physical system. The latter will be divided in four terms, $H = H_S + H_B+ H_{SB}+H_d(t)$, consisting of the system Hamiltonian $H_S$, the environment Hamiltonian $H_B$, the system-environment interaction $H_{SB}$, and the driving term $H_d(t)$. In the interaction picture representation, Eq.\ \eqref{eq:LvN} transforms into
\begin{equation}
    \label{eq:LvNint}
     i\hbar\frac{d}{dt} \rho_I(t) = [V_I,\rho_I],
\end{equation}
 with $V_I$ the interaction Hamiltonian, and the subindex $I$ indicates that the operator is in the interaction form, defined below. Most frequently, we take $V$ to equal $H_{SB}$, such that the unperturbed Hamiltonian,  $H_o= H - V$, carries the driving term. Alternatively, we consider the situation where $H_d(t)$ is included in the interaction term $V = H_{SB}+H_d(t)$, resulting also in a time-independent $H_o$. Once a choice for $V$ is made, one defines the interaction representation of an operator $A$ by the transformation
 \begin{equation}
     \label{eq:intpic}
     A_I = e^{+i H_o t /\hbar} A e^{-i H_o t /\hbar}.
 \end{equation}

 The standard Markov-Born approximation results in the following integro-differential equation
 \begin{equation}\label{eq:LvMB}
     \frac{d}{dt} \rho^S (t) = \frac{i}{\hbar}[H_S, \rho^S(t)] -\frac{1}{2\hbar^2}\int_{-\infty}^\infty d t' \; e^{-i H_S t / \hbar } \; {\rm Tr}_B \left\{[ V_I(t ),[V_I(t'),\rho_I(t)]]\right\}e^{+i H_S t / \hbar },
 \end{equation}
which can be integrated, assuming that the bath $H_B$ is in thermodynamic equilibrium with corresponding density matrix $\rho^B_{\rm eq}$, and the initial density matrix $\rho_o$ is the tensor product $\rho^S(0)\otimes \rho^B_{\rm eq}$.
 The right-hand side of Eq.\ \eqref{eq:LvMB} involves at least four terms, including products of $H_d(t) H_d(t')$. These terms introduce energy distribution terms in the form of Gaussian or Dirac delta functions when $V = H_{SB}+H_d(t)$.
 
  As an illustration, we consider a driven two-level system $H_S = \varepsilon_1 \hat d_1^\dagger \hat d_1 +\varepsilon_2 \hat d_2^\dagger \hat d_2 $ coupled to a fermionic bath with driving Hamiltonian
  \begin{equation}\label{eq:Hdcase2}
  H_d(t) = (\hat x + \hat x^\dagger )\int_{-\infty}^\infty d v \frac{1}{\sqrt{2\pi \eta^2}}e^{-\frac{(\omega'-v)^2}{2\eta^2}} \cos( v t ), 
  \end{equation}
  where $\hat x = \hat d_2^\dagger \hat d_1$. Substituting Eq.\ \eqref{eq:Hdcase2} into 
  Eq.\ \eqref{eq:LvMB}, we obtain a differential equation of the form in Eq.\ \eqref{eq:B2}. Specifically, the commutator in Eq.\ \eqref{eq:LvMB} results in four terms, including products of the type $H_{d,I}(t) H_{d,I}(t')$. Considering a representation in the energy basis of $H_S$ following the procedure in Refs.\ \cite{ochoa2022,breuer}, we arrive to terms proportional to the integral
  \begin{equation}\label{eq:int2}
      \int_{-\infty}^\infty d t' e^{-i(\varepsilon_\alpha - \varepsilon_\beta)(t - t')/\hbar} \int_{-\infty}^\infty d v \frac{1}{\sqrt{2\pi \eta^2}}e^{-\frac{(\omega'-v)^2}{2\eta^2}} \cos( v t'), 
   \end{equation}
with $\alpha,\beta \in {1,2}$.  Equation \ref{eq:int2} integrates to 
\begin{equation}
    \sqrt{\frac{\pi}{2 \eta^2} }
    \left( \exp\left(-\frac{(\omega'-(\varepsilon_\alpha - \varepsilon_\beta)/\hbar)^2}{2 \eta^2}\right) e^{-i(\varepsilon_\alpha -\varepsilon_\beta)t/\hbar} +\exp\left(-\frac{(\omega'+(\varepsilon_\alpha - \varepsilon_\beta)/\hbar)^2}{2 \eta^2}\right) e^{+i(\varepsilon_\alpha -\varepsilon_\beta)t/\hbar} \right).
\end{equation}

  In the limit of vanishing $\eta$, the resulting differential equation coincides with the monochromatic case in Eq.\ \eqref{eq:B1}.
 In this work, we investigate the solution set of Eq.\ \eqref{eq:main} in the monochromatic and broadened cases. In particular, noting that the $\delta(\varepsilon)$ distribution can be approximated as the limit of a sequence of distributions $\phi_\eta(\varepsilon)$ with an integrable kernel in the distributional sense, i.e, 
\begin{equation}
    \lim_{\eta \to 0} \int_{\Omega} d\varepsilon \, \phi_\eta(\varepsilon) \psi(\varepsilon) = \langle \delta, \psi \rangle,
\end{equation}
 with $\Omega \subseteq \mathbb{R}$, and $\psi \in \mathcal{D}(\Omega)$ a test function, we consider for instance the 1D differential equation
 \begin{equation}
    \frac{d}{dt} \rho_{\varepsilon,\eta}(t) = - [a+ f(t) \phi_\eta(\varepsilon)] \rho_{\varepsilon,\eta} (t),\label{eq:diffeqETA}
\end{equation}
whose solution is 
 \begin{equation}
    \rho_{\varepsilon,\eta}(t) = \exp\left\{- a t - \left(\int_0^t f(t') dt'\right) \phi_{\eta}(\varepsilon) \right\}\rho_o  .
\end{equation}
We investigate the existence of the limit 
\begin{equation}
    \lim_{\eta \to 0}  \rho_{\varepsilon,\eta}(t)  = \rho_\varepsilon(t)
\end{equation}
as a distribution. Moreover, since $\phi_\eta(\varepsilon)$ is integrable, we wish to find
\begin{equation}
     \lim_{\eta \to 0} \int_{\Omega} d \varepsilon\, \rho_{\varepsilon,\eta}(t) |\Psi(\varepsilon)|^2  = \langle \rho_\varepsilon(t), |\Psi(\varepsilon)|^2 \rangle
\end{equation}
for any $\Psi(\varepsilon) \in \mathcal{L}_2(\mathbb{R})$. Unfortunately, this strategy is problematic, as this limit cannot be achieved unless it is trivial in the sense described below. Moreover, the exponential of a distribution is in general ill-defined\cite{remy2018liouville,fan2026semiclassical}. We will subsequently consider solutions resulting from the iterated substitution of 
    \begin{equation}\label{eq:Iter}
        \rho_{\varepsilon,\eta}(t) =\rho_o-\int_0^t dt'\left[a +  f(t') \phi_{\eta}(\varepsilon) \right] \rho_{\varepsilon,\eta}(t)
    \end{equation}
for the broadened case and compare it with the Markovian case in Sec. \ref{sec:case2}.

\section{Monochromatic differential equation}\label{sec:case1}

We begin by studying the monochromatic case in Eqs.\ \eqref{eq:main} and \eqref{eq:B1}, in its simplest one dimension form  

\begin{equation} \label{evolutioneq}
    \frac{d}{dt} \rho_\varepsilon(t) = \delta(\varepsilon) \rho_\varepsilon(t).
\end{equation}
In the following, we take  $\rho_\varepsilon(t)$ as a distribution in $\mathcal{D}'(\mathbb{R}^2)$ with the variables $\varepsilon$ and $t$ and $\delta(\varepsilon) \in \mathcal{D}'(\mathbb{R})$ is the Dirac delta distribution centered at $\varepsilon=0$. Our analysis of Eq.\ \eqref{evolutioneq} will depend on the concept of a product of two tame distributions,  which we introduce below in Sec.\ \ref{sec:proddis}, definition \ref{productdistribution} for the family of tame distributions. This will allow us to conclude that the solutions to Eq.\ \eqref{evolutioneq} are trivial, as defined in \ref{trivialsolution} below. This is a consequence of the fact that the left and right-hand sides of Eq.\ \ref{evolutioneq} above distinguish between the $\varepsilon$ and $t$ variables.

\subsection{Tame distributions.}\label{sec:proddis}

In general, the notion of a product between distributions is not well-defined.  Here, we identify a subclass of distributions in $\R ^n$ which share properties that will allow for a formal definition of a product between distributions in this subclass. \\
\\We begin by reviewing the method of approximating distributions with test functions. Consider an open set $\Omega \in \R^n$, a distribution $\rho \in \mathcal{D}'(\Omega),$ and a test function $\psi \in C_c^\infty(\R^n)$ satisfying $\int \psi = 1.$  Take an increasing sequence of precompact open sets $V_j$ in $\R^n$ such that $\bigcup_{j = 1}^\infty V_j = \Omega.$ By the $C^\infty$ version of the Urysohn lemma, there exist $\zeta_j \in C_c^\infty(\Omega)$ such that $\zeta_j = 1$ on $\overline{V}_j$. Consequently, $\zeta_j \rho \to \rho$ as a distribution in the limit $j \to \infty$.

In the following, we refer to the \emph{Urysohn test functions} as the test functions $\zeta_j$ defined in $V_j = (-j,j)^{\times n}$.

Let $\psi \in C_c^\infty(\R)$ be a test function and $\gamma > 0$ a real number.  We define 
\begin{equation}
\psi_\gamma(x) = \frac{1}{\gamma^n} \psi\left( \frac{x}{\gamma} \right),
\end{equation}
and consider the family of convolutions $\rho * \psi_\gamma$. Introducing the transformations  $\tau_x: \, f(y) \mapsto f(y - x)$ and $\tilde{(\cdot)} : \, f(y) \mapsto f(-y)$, we note that 
\begin{equation}
 [\rho * \psi_\gamma](x) = \langle \rho, \tau_x \tilde{\psi}_\gamma \rangle.
 \end{equation}
 and also $\zeta_j (\rho * \psi_\gamma) \to \zeta_j \rho$ in $\mathcal{D}'(\Omega)$ as $\gamma \to 0$. 
 
 Then, since\cite{folland} $\phi * \psi_{1/j} \to \phi$ in $C_c^\infty(\Omega)$ as test functions when $j \to \infty$, $\zeta_j(\rho * \psi_{1/j}) \to \rho$ as distributions (see Theorem 5.5 of Ref.\  \citenum{kolk}). We denote $\rho_j := \zeta_j(\rho * \psi_{1/j})$ and refer to the sequence $\{\rho_j\}$ as a \emph{convolutional approximation} of $\rho.$  This will be the first element in defining distributional products. \\

 Next, we prove the following result, which will be very useful in characterizing tame distributions and defining their product.

 \begin{lemma} \label{vanishingdistribution}
 Let $\rho \in \mathcal{D}'(\R^n)$. If for all $\varphi \in C_c^\infty(\R^n)$ such that $\int \varphi \neq 0$ we have $\langle \rho,\varphi \rangle = 0$, then $\rho$ is the zero distribution.
\end{lemma} 

\begin{proof}
    Take $\rho$ as defined above and consider an arbitrary non-zero test function $\varphi \in C_c^\infty(\R^n).$ We show that $\langle \rho,\varphi \rangle = 0.$ Note that if $\int \varphi \neq 0,$ we are done by hypothesis, so we can take $\int \varphi = 0$ without loss of generality. \\
    \\Now choose $k \in \R$ such that $(-k,k)^{\times n} \supset \supp \varphi.$ Define $$S_i = [\varphi^{-1}(i - 2,i)] \cap (-k,k)^{\times n} \quad \text{for} \quad i \in \{ a := \lceil \min \varphi \rceil + 1,\ldots,0,\ldots,b := \lceil \max \varphi \rceil + 1 \}.$$ By continuity, $\{S_i\}$ is an open cover for $\supp \varphi.$ Choose a partition of unity $\{\phi_i\}_{i = a}^b$ on $\supp \varphi$ subordinate to $\{S_i\},$ meaning that $\sum_{i = a}^b \phi_i \equiv 1$ on $\supp \phi,$ $\supp \phi_i \subset S_i,$ and $0 \leq \phi_i \leq 1.$ Since $\varphi$ satisfies $\int \varphi = 0$ and is not the zero function, there exists $0 < \epsilon < \min\{1,||\varphi||_{L^\infty}\},$ and furthermore by the intermediate value theorem there exists $x_\epsilon \in S_1$ such that $\varphi(x_\epsilon) = \epsilon.$ Next, by continuity there exists $r > 0$ such that $\varphi \Big|_{B_r(x_\epsilon)}$ is bounded between $\epsilon/2$ and $\epsilon.$ We can then define $$\Tilde{\phi}(x) = \begin{cases}
        e^{-\frac{1}{1 - [(2r)^{-1}(x - x_\epsilon)]^2}}, \quad \text{when } ||x - x_\epsilon|| < 2r \\ 0 \quad \text{otherwise}
    \end{cases}$$ so that $\Tilde{\phi} \in C_c^\infty(\R^n),$ $0 \leq \Tilde{\phi} \leq 1,$ and $\supp \Tilde{\phi} \subsetneq B_r(x_\epsilon).$ \\ 
    \\Now, note that $\sum_{i = a}^b \varphi \phi_i = \varphi$ and for $i \neq 0,$ $\int \varphi \phi_i \neq 0$ by definition. If $\int \varphi \phi_1 \neq 0,$ then $\int \varphi \phi_i \neq 0$ for all $i \in \{a,\ldots,0,\ldots,b\},$ meaning that $\langle \rho,\varphi \phi_i\rangle$ and hence $$\langle \rho,\varphi\rangle = \sum_{i = a}^b \langle \rho,\varphi \phi_i\rangle = 0.$$ Conversely, if $\int \varphi \phi_1 = 0,$ define $$\begin{cases}
        \Tilde{\phi}_i := \phi_i \quad \text{for } i \in \{ a,\ldots,b \} \backslash \{1\} \\ \Tilde{\phi}_1 := \phi_1 - \Tilde{\phi} \\ \Tilde{\phi}_{a - 1} := \Tilde{\phi}
    \end{cases}.$$ Therefore, since $\int \varphi \Tilde{\phi} > 0,$ all of the $\Tilde{\phi}_i$ satisfy $\int \varphi \Tilde{\phi}_i \neq 0$ and consequently $\langle \rho,\varphi \Tilde{\phi}_i \rangle = 0.$ Additionally, it is clear that $\sum_{i = a - 1}^b \varphi \Tilde{\phi}_i = \varphi,$ so $$\langle \rho,\varphi\rangle = \sum_{i = a - 1}^b \langle \rho,\varphi \Tilde{\phi_i}\rangle = 0.$$ This completes the proof.
\end{proof} We can restate this result as follows: \begin{corollary}
    Let $\rho \in \mathcal{D}'(\R^n).$ Then there exist corresponding convolution seeds $\psi^\sigma \in \mathcal{D}'(\R)$ and $\psi^\rho \in \mathcal{D}'(\R^2)$ such that $$\int \psi^\sigma(\varepsilon) \, d\varepsilon = 1 \quad  \text{and}  \int \psi^\rho(\varepsilon,t) \, d\varepsilon \, dt = 1,$$
and
 \begin{equation}\label{eq:condDiff0}
      \langle \sigma,\psi^\sigma \rangle \neq 0 \quad \text{and} \quad \langle \rho, \psi^\rho \rangle \neq 0.
\end{equation}
\end{corollary} With these results in hand, we now formulate notions of optimal seed test functions and tame distributions which will be important for our work with products of tame distributions.

\begin{definition}
    (Optimal seed) Let $\rho \in \mathcal{D}(\R^n) \backslash \{0\}$ and $\psi \in \mathcal{D}(\R^n).$ Then $\psi$ is an optimal seed for $\rho$ provided $\int \psi = 1$ and $\langle \rho,\psi \rangle \neq 0.$
\end{definition} The existence of optimal seeds for non-zero distributions (Lemma \ref{vanishingdistribution}) is crucial to the proof of our main result for the monochromatic case, as it ensures the blowup (i.e. non-existence) of non-trivial solutions. \\
\\We now present the space of distributions on which we can define a notion of product.

\begin{definition} (Tame distributions) \label{tamedistribution}
    Let $\rho,\xi \in \mathcal{D}'(\R^n)$. Then $\rho$ is a tame distribution with respect to $\xi$ (and vice versa) if, for any convolutional approximations $\{ \rho_j \}$ of $\rho$ and $\{ \xi_j \}$ of $\xi$, \begin{enumerate}
        \item the limits $\lim_{j \to \infty} \langle \rho\xi_j,\varphi\rangle$ and $\lim_{j \to \infty} \langle \rho_j\xi,\varphi\rangle$ exist in $\R$ and agree for all $\varphi \in \mathcal{D}(\R)$
        \item the above limits are independent of the choice of convolutional approximation.
    \end{enumerate}
\end{definition}

\begin{definition}(Product of tame distributions)\label{productdistribution}
  Let $\rho,\xi $ be tame distributions in $\mathcal{D}'(\R^n)$, and $\{ \rho_j \},\{ \xi_j \}$ corresponding convolutional approximations.  The product $\rho,\xi$ is the linear functional which acts on $\mathcal{D}(\R^n)$ by $\varphi \mapsto \lim_{j \to \infty} \langle \rho\xi_j,\varphi\rangle = \lim_{j \to \infty} \langle \rho_j\xi,\varphi\rangle$.  
\end{definition} \textbf{Remark:} It is a standard result of distribution theory that if $F_j \in \mathcal{D}'(\R^n)$ yield a finite limit $\lim_{j \to \infty} F_j(\varphi)$ for every $\varphi \in \mathcal{D}(\R^n),$ then $F(\varphi) := \lim_{j \to \infty} F_j(\varphi)$ satisfies $F \in \mathcal{D}'(\R^n)$ \cite{bogachev2020real}. Hence, the product of tame distributions is also a distribution. \\
\\Note that if $\rho$ is a tame distribution with respect to the 1D Dirac delta distribution (acting on $\mathcal{D}(\R^2)$), one can make sense of the right-hand side of Eq \ref{evolutioneq} as a linear functional on $\mathcal{D}(\R^2)$ and thus evaluate equality with the left-hand side as linear functionals. \\
\\It is now prudent to check that distribution pairs for which a canonical product distribution exists, namely a test function multiplied by an arbitrary distribution, are tame distributions as defined in Definition \ref{tamedistribution} :

\begin{lemma} \label{tametestfns}
    Consider $\xi \in \mathcal{D}'(\R^n)$ and $\rho \in \mathcal{D}'(\R^m),$ where $n \leq m.$ If either $\xi$ or $\rho$ equals the distribution for some test function in $C_c^\infty(\R^n)$ or $C_c^\infty(\R^m)$ respectively, then $\xi$ and $\rho$ are tame distributions with respect to each other, and furthermore the resulting product distribution agrees with the canonical definition.
\end{lemma} \begin{proof}
    First consider the case where $\xi \in C_c^\infty(\R^n).$ Then no matter which seed function $\psi \in C_c^\infty(\R^n)$ one chooses, it follows that $\xi * \psi_{1/j} \to \xi$ as $j \to \infty$ in the test function topology\cite{folland}. Now consider any sequence of Urysohn test functions $\zeta_j \in C_c^\infty(\R^n)$ which are each identical to $1$ on the corresponding intervals $[-j,j]^{\times n}.$ Then if $\supp \xi \subset [-M,M]^n$ and $\supp \psi \subset [-N,N]^n,$ then $\supp (\xi * \psi_{1/j}) \subset [-M - N/j,M + N/j]^{\times n}.$ In particular, for $j > \max\{M + 1,N\},$ one has that $\zeta_j$ is identically 1 on $\supp (\xi * \psi_{1/j}).$ In particular, $\xi_j := \zeta_j(\xi * \psi_{1/j}) \to \xi$ in the $C_c^\infty(\R^n)$ test function topology. Clearly this implies also that $\xi_j \varphi \to \xi \varphi$ in the $C_c^\infty(\R^m)$ test function topology for arbitrary $\varphi \in C_c^\infty(\R^m).$ Hence, by continuity of $\rho$ in the $C_c^\infty(\R^m)$ test function topology, $$\lim_{j \to \infty} \langle \xi_j \rho,\varphi \rangle = \lim_{j \to \infty} \langle \rho,\xi_j \varphi \rangle = \langle \rho,\xi \varphi \rangle.$$ Furthermore, since $\xi \in C_c^\infty(\R^n),$ for any convolutional approximation $\{\rho_j\}$ satisfying the conditions of Definition \ref{productdistribution}, $\rho_j \to \rho$ as distributions, so for $\varphi \in C_c^\infty(\R^m)$ we have $$\lim_{j \to \infty} \langle \xi \rho_j,\varphi \rangle = \lim_{j \to \infty} \langle \rho_j,\xi \varphi \rangle = \langle \rho,\xi \varphi \rangle,$$ completing the proof of this case. \\
    \\Next suppose $\rho \in C_c^\infty(\R^m).$ The proof will be almost the same as the previous case. As before, no matter which seed function $\psi \in C_c^\infty(\R^m)$ one chooses, it follows that $\rho * \psi_{1/j} \to \xi$ as $j \to \infty$ in the test function topology. Now consider any sequence of Urysohn test functions $\zeta_j \in C_c^\infty(\R^m)$ which are each identical to $1$ on the corresponding boxes $[-j,j]^{\times m}.$ Then if $\supp \rho \subset [-M,M]^{\times m}$ and $\supp \psi \subset [-N,N]^{\times m},$ then $\supp (\rho * \psi_{1/j}) \subset [-M - N/j,M + N/j]^{\times m}.$ In particular, for $j > \max\{M + 1,N\},$ one has that $\zeta_j$ is identically 1 on $\supp (\rho * \psi_{1/j}).$ In particular, $\rho_j := \zeta_j(\rho * \psi_{1/j}) \to \rho$ in the $C_c^\infty(\R^m)$ test function topology. Clearly this implies also that $\xi_j \varphi \to \rho \varphi$ in the $C_c^\infty(\R^m)$ test function topology for arbitrary $\varphi \in C_c^\infty(\R^m).$ Hence, by continuity of $\xi_j$ (that is, $\xi_j \otimes 1^{\otimes (m - n)}$) in the $C_c^\infty(\R^m)$ test function topology, $$\lim_{j \to \infty} \langle \xi \rho_j,\varphi \rangle = \lim_{j \to \infty} \langle \xi,\rho_j \varphi \rangle = \langle \xi,\rho \varphi \rangle.$$ Furthermore, since $\rho \in C_c^\infty(\R^m),$ for any convolutional approximation $\{\xi_j\}$ satisfying the conditions of Definition \ref{productdistribution}, $\xi_j \to \xi$ as $\mathcal{D}'(\R)$ distributions, meaning by definition that $\xi_j \otimes 1^{\otimes (m - n)} \to \xi \otimes 1^{\otimes (m - n)}$ in $\mathcal{D}'(\R^m).$ So, for $\varphi \in C_c^\infty(\R^m)$ we have $$\lim_{j \to \infty} \langle \xi_j \rho,\varphi \rangle = \lim_{j \to \infty} \langle \xi_j,\rho \varphi \rangle = \langle \xi,\rho \varphi \rangle,$$ completing the proof.
\end{proof}
    
Thus, any distribution with a $C_c^\infty$ kernel is tame with respect to any other distribution.

\subsection{Solutions to Eq.\ \eqref{evolutioneq} are trivial}
 Having introduced a notion for the product of two distributions, we provide an analysis of solutions to Eq \ref{evolutioneq}. Trivially, one can check that any test function $f(\varepsilon) \in C_c^\infty(\R)$ that satisfies $f(0) = 0$ yields a distributional solution. Specifically, one finds that $\langle \partial_t f,\varphi \rangle = \langle \delta_\varepsilon f,\varphi \rangle = 0$ for all $\varphi \in C_c^\infty(\R^2).$ We can use this property to make a new definition: 
 
 \begin{definition} \label{trivialsolution}
    A distributional solution $\rho \in C_c^\infty(\R^2)$ to Eq \ref{evolutioneq} via Definition \ref{productdistribution} is called \textbf{trivial} if $\langle \partial_t \rho,\varphi \rangle = \langle \delta_\varepsilon \rho,\varphi \rangle = 0$ for all $\varphi \in C_c^\infty(\R^2).$ (In other words, if both sides of the differential equation evaluate to the zero distribution.)
\end{definition} 

This leads to the main observation associated with the possible solutions to the monochromatic case: 

\begin{theorem}\label{th:monochroSol}
    All solutions of Eq. \ref{evolutioneq} are trivial.
\end{theorem} 

\begin{proof}
    Suppose for contradiction that there exists a non-trivial distributional solution $\rho \in C_c^\infty(\R^2).$ Since $\rho$ is a solution to Eq \ref{evolutioneq}, there exist convolution seed functions $\psi^\delta \in C_c^\infty(\R)$ and $\psi^\rho \in C_c^\infty(\R^2)$ satisfying the conditions of Definition \ref{productdistribution} as well as Urysohn test functions $\{\zeta^\delta_j\} \in C_c^\infty(\R)$ and $\{ \zeta^\rho_j \} \in C_c^\infty(\R^2)$ such that we can define $$\langle \delta_\varepsilon \rho,\varphi \rangle = \lim_{j \to \infty} \langle \delta_\varepsilon \rho_j,\varphi \rangle = \lim_{j \to \infty} \langle \delta_j \rho,\varphi \rangle \quad \text{for } \varphi \in C_c^\infty(\R^2).$$ Here, recall that $\delta_j := \zeta^\delta_j (\delta_\varepsilon * \psi^\delta)$ and $\rho_j := \zeta^\rho_j (\rho * \psi_{1/j}^\rho),$ with 
    \begin{align*}
        &[\delta_\varepsilon * \psi_{1/j}^\delta](x) = \langle \delta_\varepsilon, \tau_x \Tilde{\psi}_{1/j}^\delta \rangle = \psi_{1/j}^\delta(x) \quad \text{and} \quad [\rho * \psi_{1/j}^\rho](x) = \langle \rho, \tau_x \Tilde{\psi}_{1/j}^\rho \rangle, \\ &\text{with} \quad \psi_\gamma(x) = \frac{1}{\gamma^n} \psi\left( \frac{x}{\gamma} \right) \quad \text{for} \quad \psi \in C_c^\infty(\R^n), \quad \gamma > 0.
    \end{align*} 
    Focusing on the first of these, we have $\delta_j = \zeta^\delta_j \psi_{1/j}^\delta.$ Moreover, $\langle \delta_\varepsilon,\psi^\delta \rangle \neq 0,$ so $\psi^\delta(0) \neq 0.$ Observe also that by definition of $\delta_\varepsilon,$ we obtain the following simplification: 
    
    \begin{equation} \label{deltatestsimplification}
        \lim_{j \to \infty} \langle \delta_\varepsilon \rho_j,\varphi \rangle = \lim_{j \to \infty} \langle \delta_\varepsilon \otimes 1,\rho_j \varphi \rangle = \lim_{j \to \infty} \left\langle \delta_\varepsilon,\int \rho_j(\varepsilon,t) \varphi(\varepsilon,t) \, dt \right\rangle = \lim_{j \to \infty} \int \rho_j(0,t) \varphi(0,t) \, dt \quad \text{for } \varphi \in C_c^\infty(\R^2).
    \end{equation} 
    
    Now, since $\rho$ is not a trivial distribution, there exists $\phi \in C_c^\infty(\R^2)$ such that $$\langle \partial_t \rho,\phi \rangle = \langle \delta_\varepsilon \rho,\phi \rangle \neq 0 \implies \lim_{j \to \infty} \int \rho_j(0,t) \varphi(0,t) \, dt =: C \neq 0.$$ One then computes that 
    
    \begin{align*}
        \langle \rho,\partial_t^2 \phi \rangle &= -\langle \partial_t \rho,\partial_t \phi \rangle \\ &= -\langle \delta_\varepsilon \rho,\partial_t \phi \rangle \\ &= -\lim_{i \to \infty} \langle \rho,\delta_i \partial_t \phi \rangle \\ &= -\lim_{i \to \infty} \langle \rho,\partial_t(\delta_i \phi) \rangle \\ &= \lim_{i \to \infty} \langle \partial_t \rho, \delta_i \phi \rangle \\ &= \lim_{i \to \infty} \langle \delta_\varepsilon \rho, \delta_i \phi \rangle \\ &= \lim_{i \to \infty} \lim_{j \to \infty} \int \rho_j(0,t) \delta_i(0) \phi(0,t) \, dt \\ &= \lim_{i \to \infty} \delta_i(0) \underbrace{\lim_{j \to \infty} \int \rho_j(0,t) \phi(0,t) \, dt}_{C \neq 0} \\ &= C \lim_{i \to \infty} \delta_i(0).
    \end{align*} 
    
    Finally, as noted above, $\delta_j = \zeta_j^\delta \psi_{1/j}^\delta,$ so if $\supp \psi^\delta \subset [-K,K],$ then for $j \geq K$ (actually even for smaller $j$), $\delta_j = \psi_{1/j}^\delta.$ Therefore, $$\lim_{i \to \infty} \delta_i(0) = \lim_{i \to \infty} \psi_{1/i}^\delta(0) = \lim_{i \to \infty} i \cdot\psi\left( \frac{0}{i} \right) = \underbrace{\psi(0)}_{\neq 0} \lim_{i \to \infty} i,$$ which is an infinite quantity. We have thus shown that $\langle \rho,\partial_t^2 \phi \rangle$ is an infinite quantity, contradicting $\rho$ being a well-defined distribution. This completes the proof by contradiction.
\end{proof}

This result implies that we cannot obtain physical solutions to the monochromatic driven model from the interacting picture approach introduced in Sec.\ \ref{sec:mainresults}. It also implies that an iterative approximation to the solution of Eq.\ \eqref{evolutioneq} is not well founded. However, when finite broadening is allowed, such as in Eqs.\ \eqref{eq:B2} and \eqref{eq:Hdcase2}, iterative solutions provide a simple representation of the density matrix. We will explore this situation next.
 
\section{Iterative solution to the broadened case}\label{sec:case2}
 
In this section, we study the solutions to Eqs.\ \eqref{eq:main} with the condition in Eq.\ \eqref{eq:B2} 
\begin{equation}\label{eq:SolIterCase2}
    \partial_t \rho_\varepsilon(t) = -[aA + bf(t)B_\varepsilon] \rho_\varepsilon(t), \quad (B_\varepsilon)_{i,j} = \frac{\beta_{ij}}{\sqrt{2\pi \sigma^2}} e^{-\frac{\varepsilon^2}{2\sigma^2}},
\end{equation}
following a generalization of the iterative substitution described in Sec.\ \ref{sec:mainresults}, leading to the form in Eq.\ \eqref{eq:Iter}. Since the matrix $A$ is bounded, so is $aA + bf(t)B_\varepsilon$.  We restrict our consideration to a compact time interval $[\alpha,\beta]$ and impose the condition $f \in L^\infty([\alpha,\beta]).$  The latter condition and the theory of product integration\cite{slavik}, imply that  $aA + bf(t)B_\varepsilon$ is continuous in time $t$ and we can write the solution to Eq.\ \eqref{eq:SolIterCase2} in the following form   

\begin{equation}\label{eq:IterMain}
    \rho_\varepsilon(t) = \left[ I + \sum_{k = 1}^\infty (-1)^k \int_\alpha^t \int_\alpha^{t_k} \cdots \int_\alpha^{t_2} [aA + bB_\varepsilon f(t_k)] \cdots [aA + bB_\varepsilon f(t_1)] \, dt_1 \cdots dt_k\right] \rho_\varepsilon(0).
\end{equation}

In general, Eq.\ \eqref{eq:IterMain} does not find a simpler representation, except when $A$ and $B_\varepsilon$ are commuting matrices. In such a case, it is possible to prove that the evolution of $\rho_\varepsilon(t)$ is determined by an exponential matrix, and that Eq.\ \eqref{eq:IterMain} is equivalent to 

\begin{equation}\label{eq:rhoExp}
    \rho_\varepsilon(t)=\exp{ -\int_\alpha^t d t_1 [aA + bf(t_1)B_\varepsilon ] }\rho_\varepsilon(0).
\end{equation}

Here, we characterize the $\rho_\varepsilon(t)$ in Eq.\ \eqref{eq:IterMain} as an infinite series of nested commutators between the matrices $A$ and $B_\varepsilon$. 
  
  Exponential propagators naturally arise when the dynamical system follows a Markovian, memoryless evolution\cite{breuer} and have also been considered in the study of periodically-driven systems\cite{ochoa2022,ochoa2024}.  Below, we obtain an upper bound on $||e^{-[aAt + bB_\varepsilon \int_\alpha^t f(t) \, dt]} - \rho_\varepsilon(t)||$ in any sub-multiplicative norm (e.g., Frobenius or spectral) and look for corrections in terms of commutators between $A$ and $B_\varepsilon.$

\subsection{Bounds in the Frobenius norm}
Here we compute an upper bound 
\begin{equation}\label{eq:diffBroad}
 O =||e^{-[aAt + bB_\varepsilon \int_\alpha^t f(t) \, dt]} - \rho_\varepsilon(t)||
\end{equation}
in the Frobenius norm. Recall that 
\begin{equation}
e^{-[aAt + bB_\varepsilon \int_\alpha^t f(t) \, dt]} = I + \sum_{k = 1}^\infty (-1)^k \frac{1}{k!} \left[aAt + bB_\varepsilon \int_\alpha^t f(t) \, dt\right]^k
\end{equation}
and compute that 
\begin{align*}
    \left[aAt + bB_\varepsilon \int_\alpha^t f(t) \, dt\right]^k &= \left(\int_\alpha^t [aA + bB_\varepsilon f(t)] \, dt\right)^k = \int_\alpha^t \cdots \int_\alpha^t [aA + bB_\varepsilon f(t_k)] \cdots [aA + bB_\varepsilon f(t_1)] \, dt_1 \cdots dt_k.
\end{align*} 

We let $S_k$ be the symmetric group of size $k$ and for $\pi \in S_k$ define the set
$P_\pi^k := \{ (t_k,\ldots,t_1) \in [\alpha,t]^{\times k}; \quad t_{\pi(k)} > \ldots > t_{\pi(1)} \}.$   Then for $\pi_1 \neq \pi_2,$ $P_{\pi_1}^k \cap P_{\pi_2}^k = \varnothing.$ Furthermore, the disjoint union $\bigsqcup_{\pi \in S_k} P_\pi^k$ contains all $(t_k,\ldots,t_1) \in [\alpha,t]^{\times k}$ for which the $t_i$ are all distinct. Notice then that the set $R_k = [\alpha,t]^{\times k} - \bigcup_{\pi \in S_k} P_\pi^k$ is the set of values $(t_k,\ldots,t_1) \in [\alpha,t]^{\times k}$ for which $t_i = t_j$ for some $i \neq j.$ Next, letting $$B_{i,j} = \{ (t_k,\ldots,t_1) \in [\alpha,t]^{\times k}; \quad t_i = t_j \},$$ it is clear that $$R_k \subset \bigcup_{i = 1}^k \bigcup_{j = 1}^k B_{i,j}.$$ Since the $B_{i,j}$ define $k - 1$ dimensional manifolds in the $k$ dimensional space $[\alpha,t]^{\times k},$ they are all Borel measure zero, meaning that $R_k$ is also a null set. In particular, for any $k \in \N$ we have \begin{align}
    \left[aAt + bB_\varepsilon \int_\alpha^t f(t) \, dt\right]^k &= \int_\alpha^t \cdots \int_\alpha^t [aA + bB_\varepsilon f(t_k)] \cdots [aA + bB_\varepsilon f(t_1)] \, dt_1 \cdots dt_k  \notag \\ 
    &= \int_{[\alpha,t]^{\times k}} [aA + bB_\varepsilon f(t_k)] \cdots [aA + bB_\varepsilon f(t_1)] \\ &= \int_{\bigsqcup_{\pi \in S_k} P_\pi^k} [aA + bB_\varepsilon f(t_k)] \cdots [aA + bB_\varepsilon f(t_1)] \notag \\ 
    &= \sum_{\pi \in S_k} \int_\alpha^t \int_\alpha^{t_{\pi(k)}} \cdots \int_\alpha^{t_{\pi(2)}} [aA + bB_\varepsilon f(t_{k})] \cdots [aA + bB_\varepsilon f(t_{1})] \, dt_{\pi(1)} \cdots dt_{\pi(k)} \notag \\
    &= \sum_{\pi \in S_k} \int_\alpha^t \int_\alpha^{t_k} \cdots \int_\alpha^{t_2} [aA + bB_\varepsilon f(t_{\pi(k)})] \cdots [aA + bB_\varepsilon f(t_{\pi(1)})] \, dt_{1} \cdots dt_{k}, \quad \text{taking } \pi \to \pi^{-1}. \label{eq:BlockPowK}
\end{align} 
Substituting Eq.\ \eqref{eq:BlockPowK} into  Eq.\ \eqref{eq:diffBroad} observing that $|| \rho_\varepsilon(0)|| = 1 $ yields

\begin{align}
    O &= \Big| \Big| \left(I + \sum_{k = 1}^\infty (-1)^k \frac{1}{k!} \sum_{\pi \in S_k} \int_\alpha^t \int_\alpha^{t_k} \cdots \int_\alpha^{t_2} [aA + bB_\varepsilon f(t_{\pi(k)})] \cdots [aA + bB_\varepsilon f(t_{\pi(1)})] \, dt_{1} \cdots dt_{k} \right) \notag \\ &\quad - \left( I + \sum_{k = 1}^\infty (-1)^k \int_\alpha^t \int_\alpha^{t_k} \cdots \int_\alpha^{t_2} [aA + bB_\varepsilon f(t_k)] \cdots [aA + bB_\varepsilon f(t_1)] \, dt_1 \cdots dt_k \right) \Big| \Big| \notag \\ &= \Big| \Big| \sum_{k = 1}^\infty \frac{(-1)^k}{k!} \sum_{\pi \in S_k} \int_\alpha^t \int_\alpha^{t_k} \cdots \int_\alpha^{t_2} ([aA + bB_\varepsilon f(t_{\pi(k)})] \cdots [aA + bB_\varepsilon f(t_{\pi(1)})] - [aA + bB_\varepsilon f(t_k)] \cdots [aA + bB_\varepsilon f(t_1)]) \, dt_1 \cdots dt_k  \Big| \Big| \notag \\ &\leq \sum_{k = 1}^\infty \frac{1}{k!} \sum_{\pi \in S_k} \int_\alpha^t \int_\alpha^{t_k} \cdots \int_\alpha^{t_2} \Big| \Big| ([aA + bB_\varepsilon f(t_{\pi(k)})] \cdots [aA + bB_\varepsilon f(t_{\pi(1)})] - [aA + bB_\varepsilon f(t_k)] \cdots [aA + bB_\varepsilon f(t_1)]) \Big| \Big| \, dt_1 \cdots dt_k ,\label{eq:intbound} 
\end{align} 
where the inequality follows from the fact that the sum of two absolutely convergent series results in an absolutely convergent series.

Next, we bound the integrand in Eq.\ \eqref{eq:intbound}.  Using the definition $M_\varepsilon(\tau) = aA + bB_\varepsilon f(\tau),$  we observe that
\begin{align*}
    ||[M_\varepsilon(t_r),M_\varepsilon(t_s)]|| &= ||[aA + bB_\varepsilon f(t_r)][aA + bB_\varepsilon f(t_s)] - [aA + bB_\varepsilon f(t_s)][aA + bB_\varepsilon f(t_r)]|| \\ &= ||bB_\varepsilon f(t_r) aA + aA b B_\varepsilon f(t_s) - bB_\varepsilon f(t_s) aA - a A b B_\varepsilon f(t_r)|| \\ &= ||ab[f(t_s) - f(t_r)] \cdot [A,B_\varepsilon]|| \\ &\leq 2|ab| ||f||_{L^\infty} ||[A,B_\varepsilon]||.
\end{align*} Additionally, since the Frobenius norm is sub-multiplicative, one has $$||M_\varepsilon(t_{c_1}) \cdots M_\varepsilon(t_{c_k})|| \leq (|a| \cdot ||A|| + |b| \cdot ||B_\varepsilon|| \cdot ||f||)^k.$$ 

Consider a given $\pi \in S_k \backslash \mathrm{Id},$ which has some transposition decomposition $\pi = \tau_N \cdots \tau_1$ for some $N \leq k - 1,$ where $\tau_i$ permutes $t_{I_i}$ with $t_{F_i}.$ Then, one can use commutators to switch the first coordinate corresponding to $M_\varepsilon(t_{\pi(\pi^{-1}(1))}) = M_\varepsilon(t_1)$ into the last position of the second term ($\leq k - 1$ transpositions), then the second coordinate corresponding to $M_\varepsilon(t_2),$ which again takes $\leq k - 1$ transpositions, and so on. This gives us at most $k(k - 1) \leq k^2$ terms, so their sum is bounded by $$k^2 \cdot 2|ab| \cdot ||f||_{L^\infty} \cdot || [A,B_\varepsilon]|| \cdot (|a| \cdot ||A|| + |b| \cdot ||B_\varepsilon|| \cdot ||f||)^{k - 1} \leq 4^{k - 1} \cdot 2|ab| \cdot ||f||_{L^\infty} \cdot || [A,B_\varepsilon]|| \cdot (|a| \cdot ||A|| + |b| \cdot ||B_\varepsilon|| \cdot ||f||)^{k - 1},$$ 
Such that,
$$||M_\varepsilon(t_k) \cdots M_\varepsilon(t_1) - M_\varepsilon(t_{\pi(k)}) \cdots M_\varepsilon(t_{\pi(1)})|| \leq 4^{k - 1} \cdot 2|ab| \cdot ||f||_{L^\infty} \cdot || [A,B_\varepsilon]|| \cdot (|a| \cdot ||A|| + |b| \cdot ||B_\varepsilon|| \cdot ||f||)^{k - 1}.$$ 

Thus, recalling that $\int_\alpha^t \int_\alpha^{t_k} \cdots \int_\alpha^{t_2} dt_1 \cdots dt_k = \frac{1}{k!} (t - \alpha)^k,$ we find that
\begin{equation}\label{eq:Obound}
    O \leq  2|ab|(\beta - \alpha)||f|| \cdot ||[A,B_\varepsilon]|| e^{4(\beta - \alpha)(|a| \cdot ||A|| + |b| \cdot ||B_\varepsilon|| \cdot ||f||)}.
\end{equation}
explicitly,
\begin{align}
    &||e^{-[aAt + bB_\varepsilon \int_\alpha^t f(t) \, dt]} - \rho_\varepsilon(t)|| \notag \\ &\leq \sum_{k = 1}^\infty \frac{1}{k!} \sum_{\pi \in S_k} \int_\alpha^t \int_\alpha^{t_k} \cdots \int_\alpha^{t_2} 4^{k - 1} \cdot 2|ab| \cdot ||f||_{L^\infty} \cdot || [A,B_\varepsilon]|| \cdot (|a| \cdot ||A|| + |b| \cdot ||B_\varepsilon|| \cdot ||f||)^{k - 1} \notag \\
    &\leq \sum_{k = 1}^\infty \frac{1}{k!} (t - \alpha)^k 2|ab| (k - 1) ||f|| \cdot ||[A,B_\varepsilon]|| \cdot 4^{k - 1}(|a| \cdot ||A|| + |b| \cdot ||B_\varepsilon|| \cdot ||f||)^{k - 1} \notag \\
    &\leq 2|ab|(t - \alpha)||f|| \cdot ||[A,B_\varepsilon]|| \sum_{k = 1}^\infty \frac{1}{(k - 1)!} (t - \alpha)^{k - 1} 4^{k - 1}(|a| \cdot ||A|| + |b| \cdot ||B_\varepsilon|| \cdot ||f||)^{k - 1} \notag\\
    &\leq 2|ab|(t - \alpha)||f|| \cdot ||[A,B_\varepsilon]|| e^{4(t - \alpha)(|a| \cdot ||A|| + |b| \cdot ||B_\varepsilon|| \cdot ||f||)} \notag \\
    &\leq 2|ab|(\beta - \alpha)||f|| \cdot ||[A,B_\varepsilon]|| e^{4(\beta - \alpha)(|a| \cdot ||A|| + |b| \cdot ||B_\varepsilon|| \cdot ||f||)}.
\end{align}
Note that if $[A,B_\varepsilon] = 0,$ this tells us that $\rho_\varepsilon(t) = e^{-[aAt + bB_\varepsilon \int_\alpha^t f(t) \, dt] }.$

\subsection{Bounds Over Infinite Time Interval}

We found in Eq.\ \eqref{eq:Obound} an upper bound for the difference between the exponential propagator in Eq.\ \eqref{eq:rhoExp} and the iterative solution in the broadened case, Eq.\ \eqref{eq:IterMain}, that increases exponentially with the length of the time interval. Consequently, such a bound does not permit a comparison at large time scales and the emergence of stationary states of a dynamical system.  However, a slight variation in our argument allows us to remove the time dependence from the bound. 

Let 
\begin{equation}
M'_\varepsilon(t) = a_0A_0f_0(t) + a_1A_1f_1(t),
\end{equation}
with $|\int_\alpha^t f_0(t_i) \ dt_i| < R$, and $|\int_\alpha^t f_1(t_i) \ dt_i| < S$ for all $t.$ Define $\max(|a_0|,|a_1|) = a,$ $T = \max(R,S)$ and $M = \max(||A_0||,||A_1||).$ Then we consider an upper bound for 
\begin{equation}
    O'=||e^{- \int_\alpha^t M'_\varepsilon(t') \ dt'} - \rho_\varepsilon(t)||.
\end{equation}
Resorting to the corresponding series forms, we find
\begin{align}
    O'&= \Big| \Big| \left(I + \sum_{k = 1}^\infty (-1)^k \frac{1}{k!} \sum_{\pi \in S_k} \int_\alpha^t \int_\alpha^{t_k} \cdots \int_\alpha^{t_2} M'_\varepsilon(t_{\pi(k)}) \cdots M'_\varepsilon(t_{\pi(1)}) \, dt_{1} \cdots dt_{k} \right) \notag \\ 
    &\hspace{3cm} - \left( I + \sum_{k = 1}^\infty (-1)^k \int_\alpha^t \int_\alpha^{t_k} \cdots \int_\alpha^{t_2} M'_\varepsilon(t_k) \cdots M'_\varepsilon(t_1) \, dt_1 \cdots dt_k \right) \Big| \Big| \notag \\
    &= \Big| \Big| \sum_{k = 1}^\infty \frac{(-1)^k}{k!} \sum_{\pi \in S_k} \int_\alpha^t \int_\alpha^{t_k} \cdots \int_\alpha^{t_2} \, M'_\varepsilon(t_{\pi(k)}) \cdots M'_\varepsilon(t_{\pi(1)}) - \,M'_\varepsilon(t_k) \cdots M'_\varepsilon(t_1) \, dt_1 \cdots dt_k  \Big| \Big| \notag \\
    &\leq \sum_{k = 1}^\infty \frac{1}{k!} \Big| \Big| \int_\alpha^t \int_\alpha^{t_k} \cdots \int_\alpha^{t_2} \,  \sum_{\pi \in S_k} \, M'_\varepsilon(t_{\pi(k)}) \cdots M'_\varepsilon(t_{\pi(1)} - \,M'_\varepsilon(t_k) \cdots M'_\varepsilon(t_1) \, dt_1 \cdots dt_k \Big| \Big|.\label{eq:Oprime1}
\end{align} 

Next, we define $T_j^i = a_i A_i f_i(t_j)$ and observe that the integrand in Eq.\ \eqref{eq:Oprime1} can be rewriten as follows

\begin{align}
    \sum_{\pi \in S_k} &  M'_\varepsilon(t_{\pi(k)}) \cdots M'_\varepsilon(t_{\pi(1)} - \,M'_\varepsilon(t_k) \cdots M'_\varepsilon(t_1) = \sum_{\pi \in S_k} \sum_{\substack{(i_k,\ldots,i_1)  \\ \in \{ 0,1 \}^k}} (T_{\pi(k)}^{i_k} \cdots T_{\pi(1)}^{i_1} - T_k^{i_k} \cdots T_1^{i_1})  \notag \\ &= \sum_{\pi \in S_k} \sum_{\substack{(i_k,\ldots,i_1) \\ \in \{ 0,1 \}^k}} (a_{i_k} A_{i_k} f_{i_k}(t_{\pi(k)}) \cdots a_{i_1} A_{i_1} f_{i_1}(t_{\pi(1)}) - a_{i_k} A_{i_k} f_{i_k}(t_k) \cdots a_{i_1} A_{i_1} f_{i_1}(t_1)) \notag \\ &= \sum_{\pi \in S_k} \sum_{\substack{(i_k,\ldots,i_1) \\ \in \{ 0,1 \}^k}} (a_{i_{\pi(k)}} A_{i_{\pi(k)}} f_{i_{\pi(k)}}(t_{k}) \cdots a_{i_{\pi(1)}} A_{i_{\pi(1)}} f_{i_{\pi(1)}}(t_{1}) - a_{i_k} A_{i_k} f_{i_k}(t_k) \cdots a_{i_1} A_{i_1} f_{i_1}(t_1)) \notag \\ &= \sum_{\pi \in S_k} \sum_{\substack{(i_k,\ldots,i_1) \\ \in \{ 0,1 \}^k}} [(a_{i_k} \cdots a_{i_{1}})(f_{i_{\pi(k)}}(t_{k}) \cdots f_{i_{\pi(1)}}(t_{1})) (A_{i_{\pi(k)}} \cdots A_{i_{\pi(1)}})  - (a_{i_k} \cdots a_{i_{1}})(f_{i_{k}}(t_{k}) \cdots f_{i_{1}}(t_{1})) (A_{i_{k}} \cdots A_{i_{1}})]
\end{align}

Now, using the same transposition decomposition $\pi = \tau_N \cdots \tau_1$ for some $N \leq k - 1,$ there will be at most $k^2$ terms needed to transpose $A_{i_{\pi(k)}} \cdots A_{i_{\pi(1)}}$ into $A_{i_{k}} \cdots A_{i_{1}},$ implying \begin{equation}
    ||A_{i_{\pi(k)}} \cdots A_{i_{\pi(1)}} - A_{i_{k}} \cdots A_{i_{1}}|| \leq k^2 ||[A_0,A_1]|| \cdot M^{k - 1}.\label{eq:As_bound}
\end{equation} 

This observation has as a consequence

\begin{align*}
\Big| \Big| &\int_\alpha^t \int_\alpha^{t_k} \cdots \int_\alpha^{t_2} \,  \sum_{\pi \in S_k} \, M'_\varepsilon(t_{\pi(k)}) \cdots M'_\varepsilon(t_{\pi(1)} - \,M'_\varepsilon(t_k) \cdots M'_\varepsilon(t_1) \, dt_1 \cdots dt_k \Big| \Big| =\\
    &= \Big|  \Big| \sum_{\pi \in S_k} \int_\alpha^t \int_\alpha^{t_k} \cdots \int_\alpha^{t_2} \sum_{\substack{(i_k,\ldots,i_1) \\ \in \{ 0,1 \}^k}} [(a_{i_k} \cdots a_{i_{1}})(f_{i_{\pi(k)}}(t_{k}) \cdots f_{i_{\pi(1)}}(t_{1})) (A_{i_{\pi(k)}} \cdots A_{i_{\pi(1)}})  \\ &- (a_{i_k} \cdots a_{i_{1}})(f_{i_{k}}(t_{k}) \cdots f_{i_{1}}(t_{1})) (A_{i_{k}} \cdots A_{i_{1}})] \ dt_1 \cdots dt_k \Big| \Big| \\ &= \Big| \Big| \sum_{\pi \in S_k} \sum_{\substack{(i_k,\ldots,i_1) \\ \in \{ 0,1 \}^k}} (a_{i_k} \cdots a_{i_1})(A_{i_{\pi(k)}} \cdots A_{i_{\pi(1)}} - A_{i_{k}} \cdots A_{i_{1}}) \int_\alpha^t \int_\alpha^{t_k} \cdots \int_\alpha^{t_2} (f_{i_{\pi(k)}}(t_{k}) \cdots f_{i_{\pi(1)}}(t_{1})) \ dt_1 \cdots dt_k \\ &\quad + \sum_{\pi \in S_k} \sum_{\substack{(i_k,\ldots,i_1) \\ \in \{ 0,1 \}^k}} (a_{i_k} \cdots a_{i_1})(A_{i_{k}} \cdots A_{i_{1}}) \int_\alpha^t \int_\alpha^{t_k} \cdots \int_\alpha^{t_2} (f_{i_{\pi(k)}}(t_{k}) \cdots f_{i_{\pi(1)}}(t_{1}) + f_{i_{k}}(t_{k}) \cdots f_{i_{1}}(t_{1})) \ dt_1 \cdots dt_k \Big| \Big| \\ &\leq \sum_{\pi \in S_k} \sum_{\substack{(i_k,\ldots,i_1) \\ \in \{ 0,1 \}^k}} (a^k k^2 ||[A_0,A_1]|| \cdot M^{k - 1} + 2a^k M^k T^k) \\ &= 4a^k M^{k - 1}(||[A_0,A_1]|| + MT^k).
\end{align*} 

Consequently, 

 \begin{align*}
O' &\leq \sum_{k = 1}^\infty \Big| \Big| \sum_{\pi \in S_k} \int_\alpha^t \int_\alpha^{t_k} \cdots \int_\alpha^{t_2} M'_\varepsilon(t_{\pi(k)}) \cdots M'_\varepsilon(t_{\pi(1)}) - M'_\varepsilon(t_k) \cdots M'_\varepsilon(t_1) \, dt_1 \cdots dt_k \Big| \Big| \\
&\leq \sum_{k = 1}^\infty \frac{1}{k!} 4a^k M^{k - 1}(||[A_0,A_1]|| + MT^k) \\ &\leq \frac{4}{M}||[A_0,A_1]|| (e^{aM} - 1) + 4(e^{aMT} - 1).
\end{align*} Note that an analogous result could be obtained for a larger set of matrices $A_0,\ldots,A_n$ paired with integrable functions $f_0,\ldots,f_n.$

\section{conclusions}\label{sec:conclusions}

  We investigated solutions to quantum master equations from a novel perspective. The differential equations considered, generically presented in Eq.\ \eqref{eq:main}, result from separating the total Hamiltonian so that the interaction term includes the full dynamical process. This approach yields quantum master equations including a time-independent distributional form for the energy variable. In particular, when the dynamical process is periodic with a single frequency (monochromatic driving), the energy variable is Dirac-delta distributed. We introduced the notions of tame distributions in Def. \ref{tamedistribution} and their product in Def. \ref{productdistribution} to find solutions to this type of equation, and found that the resulting equation can only have trivial solutions, as stated in Theorem \ref{trivialsolution}.

  In contrast, when the driving process is described by a broad distribution of harmonic frequencies,  solutions to the quantum master equations are no longer trivial and are given by the series in Eq.\ \eqref{eq:IterMain}. We analyzed the solutions in the broadened case by comparing the long-time evolution with that resulting from the Markovian approximation, given by an exponential evolution operator applied to the same initial condition. Our approach indicates that these two evolutions coincide only when the relevant matrix operators commute, and the difference can be bounded under particular restrictions on the system's driving.

\begin{acknowledgments}
R. W. acknowledges support from the MathQuantum REU program, NSF award DMS-2231533
\end{acknowledgments}

\newpage

\section*{Data Availability Statement}

The data that support the findings of this study are available within the article.

\appendix

\bibliography{ref_qme}

\begin{thebibliography}{27}%
\makeatletter
\providecommand \@ifxundefined [1]{%
 \@ifx{#1\undefined}
}%
\providecommand \@ifnum [1]{%
 \ifnum #1\expandafter \@firstoftwo
 \else \expandafter \@secondoftwo
 \fi
}%
\providecommand \@ifx [1]{%
 \ifx #1\expandafter \@firstoftwo
 \else \expandafter \@secondoftwo
 \fi
}%
\providecommand \natexlab [1]{#1}%
\providecommand \enquote  [1]{``#1''}%
\providecommand \bibnamefont  [1]{#1}%
\providecommand \bibfnamefont [1]{#1}%
\providecommand \citenamefont [1]{#1}%
\providecommand \href@noop [0]{\@secondoftwo}%
\providecommand \href [0]{\begingroup \@sanitize@url \@href}%
\providecommand \@href[1]{\@@startlink{#1}\@@href}%
\providecommand \@@href[1]{\endgroup#1\@@endlink}%
\providecommand \@sanitize@url [0]{\catcode `\\12\catcode `\$12\catcode
  `\&12\catcode `\#12\catcode `\^12\catcode `\_12\catcode `\%12\relax}%
\providecommand \@@startlink[1]{}%
\providecommand \@@endlink[0]{}%
\providecommand \url  [0]{\begingroup\@sanitize@url \@url }%
\providecommand \@url [1]{\endgroup\@href {#1}{\urlprefix }}%
\providecommand \urlprefix  [0]{URL }%
\providecommand \Eprint [0]{\href }%
\providecommand \doibase [0]{http://dx.doi.org/}%
\providecommand \selectlanguage [0]{\@gobble}%
\providecommand \bibinfo  [0]{\@secondoftwo}%
\providecommand \bibfield  [0]{\@secondoftwo}%
\providecommand \translation [1]{[#1]}%
\providecommand \BibitemOpen [0]{}%
\providecommand \bibitemStop [0]{}%
\providecommand \bibitemNoStop [0]{.\EOS\space}%
\providecommand \EOS [0]{\spacefactor3000\relax}%
\providecommand \BibitemShut  [1]{\csname bibitem#1\endcsname}%
\let\auto@bib@innerbib\@empty
\bibitem [{\citenamefont {Campaioli}, \citenamefont {Cole},\ and\ \citenamefont
  {Hapuarachchi}(2024)}]{campaioli2024quantum}%
  \BibitemOpen
  \bibfield  {author} {\bibinfo {author} {\bibfnamefont {F.}~\bibnamefont
  {Campaioli}}, \bibinfo {author} {\bibfnamefont {J.~H.}\ \bibnamefont {Cole}},
  \ and\ \bibinfo {author} {\bibfnamefont {H.}~\bibnamefont {Hapuarachchi}},\
  }\bibfield  {title} {\enquote {\bibinfo {title} {Quantum master equations:
  Tips and tricks for quantum optics, quantum computing, and beyond},}\
  }\href@noop {} {\bibfield  {journal} {\bibinfo  {journal} {PRX Quantum}\
  }\textbf {\bibinfo {volume} {5}},\ \bibinfo {pages} {020202} (\bibinfo {year}
  {2024})}\BibitemShut {NoStop}%
\bibitem [{\citenamefont {Nathan}\ and\ \citenamefont
  {Rudner}(2020)}]{nathan2020universal}%
  \BibitemOpen
  \bibfield  {author} {\bibinfo {author} {\bibfnamefont {F.}~\bibnamefont
  {Nathan}}\ and\ \bibinfo {author} {\bibfnamefont {M.~S.}\ \bibnamefont
  {Rudner}},\ }\bibfield  {title} {\enquote {\bibinfo {title} {Universal
  lindblad equation for open quantum systems},}\ }\href@noop {} {\bibfield
  {journal} {\bibinfo  {journal} {Physical Review B}\ }\textbf {\bibinfo
  {volume} {102}},\ \bibinfo {pages} {115109} (\bibinfo {year}
  {2020})}\BibitemShut {NoStop}%
\bibitem [{\citenamefont {Nakajima}(1958)}]{nakajima1958quantum}%
  \BibitemOpen
  \bibfield  {author} {\bibinfo {author} {\bibfnamefont {S.}~\bibnamefont
  {Nakajima}},\ }\bibfield  {title} {\enquote {\bibinfo {title} {On quantum
  theory of transport phenomena: Steady diffusion},}\ }\href@noop {} {\bibfield
   {journal} {\bibinfo  {journal} {Progress of Theoretical Physics}\ }\textbf
  {\bibinfo {volume} {20}},\ \bibinfo {pages} {948--959} (\bibinfo {year}
  {1958})}\BibitemShut {NoStop}%
\bibitem [{\citenamefont {Sarlette}\ and\ \citenamefont
  {Rouchon}(2017)}]{sarlette2017deterministic}%
  \BibitemOpen
  \bibfield  {author} {\bibinfo {author} {\bibfnamefont {A.}~\bibnamefont
  {Sarlette}}\ and\ \bibinfo {author} {\bibfnamefont {P.}~\bibnamefont
  {Rouchon}},\ }\bibfield  {title} {\enquote {\bibinfo {title} {Deterministic
  submanifolds and analytic solution of the quantum stochastic differential
  master equation describing a monitored qubit},}\ }\href@noop {} {\bibfield
  {journal} {\bibinfo  {journal} {Journal of Mathematical Physics}\ }\textbf
  {\bibinfo {volume} {58}} (\bibinfo {year} {2017})}\BibitemShut {NoStop}%
\bibitem [{\citenamefont {Zwanzig}(1960)}]{zwanzig1960ensemble}%
  \BibitemOpen
  \bibfield  {author} {\bibinfo {author} {\bibfnamefont {R.}~\bibnamefont
  {Zwanzig}},\ }\bibfield  {title} {\enquote {\bibinfo {title} {Ensemble method
  in the theory of irreversibility},}\ }\href@noop {} {\bibfield  {journal}
  {\bibinfo  {journal} {The Journal of Chemical Physics}\ }\textbf {\bibinfo
  {volume} {33}},\ \bibinfo {pages} {1338--1341} (\bibinfo {year}
  {1960})}\BibitemShut {NoStop}%
\bibitem [{\citenamefont {Gorini}, \citenamefont {Kossakowski},\ and\
  \citenamefont {Sudarshan}(1976)}]{gorini1976completely}%
  \BibitemOpen
  \bibfield  {author} {\bibinfo {author} {\bibfnamefont {V.}~\bibnamefont
  {Gorini}}, \bibinfo {author} {\bibfnamefont {A.}~\bibnamefont {Kossakowski}},
  \ and\ \bibinfo {author} {\bibfnamefont {E.~C.~G.}\ \bibnamefont
  {Sudarshan}},\ }\bibfield  {title} {\enquote {\bibinfo {title} {Completely
  positive dynamical semigroups of n-level systems},}\ }\href@noop {}
  {\bibfield  {journal} {\bibinfo  {journal} {Journal of Mathematical Physics}\
  }\textbf {\bibinfo {volume} {17}},\ \bibinfo {pages} {821--825} (\bibinfo
  {year} {1976})}\BibitemShut {NoStop}%
\bibitem [{\citenamefont {Vacchini}(2002)}]{vacchini2002quantum}%
  \BibitemOpen
  \bibfield  {author} {\bibinfo {author} {\bibfnamefont {B.}~\bibnamefont
  {Vacchini}},\ }\bibfield  {title} {\enquote {\bibinfo {title} {Quantum
  optical versus quantum brownian motion master equation in terms of covariance
  and equilibrium properties},}\ }\href@noop {} {\bibfield  {journal} {\bibinfo
   {journal} {Journal of Mathematical Physics}\ }\textbf {\bibinfo {volume}
  {43}},\ \bibinfo {pages} {5446--5458} (\bibinfo {year} {2002})}\BibitemShut
  {NoStop}%
\bibitem [{\citenamefont {Alicki}\ and\ \citenamefont
  {Lendi}(2007)}]{alicki2007quantum}%
  \BibitemOpen
  \bibfield  {author} {\bibinfo {author} {\bibfnamefont {R.}~\bibnamefont
  {Alicki}}\ and\ \bibinfo {author} {\bibfnamefont {K.}~\bibnamefont {Lendi}},\
  }\href@noop {} {\emph {\bibinfo {title} {Quantum dynamical semigroups and
  applications}}}\ (\bibinfo  {publisher} {Springer},\ \bibinfo {year}
  {2007})\BibitemShut {NoStop}%
\bibitem [{\citenamefont {Lindblad}(1976)}]{lindblad1976generators}%
  \BibitemOpen
  \bibfield  {author} {\bibinfo {author} {\bibfnamefont {G.}~\bibnamefont
  {Lindblad}},\ }\bibfield  {title} {\enquote {\bibinfo {title} {On the
  generators of quantum dynamical semigroups},}\ }\href@noop {} {\bibfield
  {journal} {\bibinfo  {journal} {Communications in mathematical physics}\
  }\textbf {\bibinfo {volume} {48}},\ \bibinfo {pages} {119--130} (\bibinfo
  {year} {1976})}\BibitemShut {NoStop}%
\bibitem [{\citenamefont {Fagnola}\ \emph {et~al.}(2019)\citenamefont
  {Fagnola}, \citenamefont {Gough}, \citenamefont {Nurdin},\ and\ \citenamefont
  {Viola}}]{fagnola2019mathematical}%
  \BibitemOpen
  \bibfield  {author} {\bibinfo {author} {\bibfnamefont {F.}~\bibnamefont
  {Fagnola}}, \bibinfo {author} {\bibfnamefont {J.~E.}\ \bibnamefont {Gough}},
  \bibinfo {author} {\bibfnamefont {H.~I.}\ \bibnamefont {Nurdin}}, \ and\
  \bibinfo {author} {\bibfnamefont {L.}~\bibnamefont {Viola}},\ }\bibfield
  {title} {\enquote {\bibinfo {title} {Mathematical models of markovian
  dephasing},}\ }\href@noop {} {\bibfield  {journal} {\bibinfo  {journal}
  {Journal of Physics A: Mathematical and Theoretical}\ }\textbf {\bibinfo
  {volume} {52}},\ \bibinfo {pages} {385301} (\bibinfo {year}
  {2019})}\BibitemShut {NoStop}%
\bibitem [{\citenamefont {Manzano}(2020)}]{manzano2020short}%
  \BibitemOpen
  \bibfield  {author} {\bibinfo {author} {\bibfnamefont {D.}~\bibnamefont
  {Manzano}},\ }\bibfield  {title} {\enquote {\bibinfo {title} {A short
  introduction to the lindblad master equation},}\ }\href@noop {} {\bibfield
  {journal} {\bibinfo  {journal} {Aip advances}\ }\textbf {\bibinfo {volume}
  {10}} (\bibinfo {year} {2020})}\BibitemShut {NoStop}%
\bibitem [{\citenamefont {Breuer}\ and\ \citenamefont
  {Petruccione}(2002)}]{breuer}%
  \BibitemOpen
  \bibfield  {author} {\bibinfo {author} {\bibfnamefont {H.-P.}\ \bibnamefont
  {Breuer}}\ and\ \bibinfo {author} {\bibfnamefont {F.}~\bibnamefont
  {Petruccione}},\ }\href@noop {} {\emph {\bibinfo {title} {The theory of open
  quantum systems}}}\ (\bibinfo  {publisher} {OUP Oxford},\ \bibinfo {year}
  {2002})\BibitemShut {NoStop}%
\bibitem [{\citenamefont {Vadimov}\ \emph {et~al.}(2021)\citenamefont
  {Vadimov}, \citenamefont {Tuorila}, \citenamefont {Orell}, \citenamefont
  {Stockburger}, \citenamefont {Ala-Nissila}, \citenamefont {Ankerhold},\ and\
  \citenamefont {M{\"o}tt{\"o}nen}}]{vadimov2021validity}%
  \BibitemOpen
  \bibfield  {author} {\bibinfo {author} {\bibfnamefont {V.}~\bibnamefont
  {Vadimov}}, \bibinfo {author} {\bibfnamefont {J.}~\bibnamefont {Tuorila}},
  \bibinfo {author} {\bibfnamefont {T.}~\bibnamefont {Orell}}, \bibinfo
  {author} {\bibfnamefont {J.}~\bibnamefont {Stockburger}}, \bibinfo {author}
  {\bibfnamefont {T.}~\bibnamefont {Ala-Nissila}}, \bibinfo {author}
  {\bibfnamefont {J.}~\bibnamefont {Ankerhold}}, \ and\ \bibinfo {author}
  {\bibfnamefont {M.}~\bibnamefont {M{\"o}tt{\"o}nen}},\ }\bibfield  {title}
  {\enquote {\bibinfo {title} {Validity of born-markov master equations for
  single-and two-qubit systems},}\ }\href@noop {} {\bibfield  {journal}
  {\bibinfo  {journal} {Physical Review B}\ }\textbf {\bibinfo {volume}
  {103}},\ \bibinfo {pages} {214308} (\bibinfo {year} {2021})}\BibitemShut
  {NoStop}%
\bibitem [{\citenamefont {Kaplanek}\ and\ \citenamefont
  {Tjoa}(2023)}]{kaplanek2023effective}%
  \BibitemOpen
  \bibfield  {author} {\bibinfo {author} {\bibfnamefont {G.}~\bibnamefont
  {Kaplanek}}\ and\ \bibinfo {author} {\bibfnamefont {E.}~\bibnamefont
  {Tjoa}},\ }\bibfield  {title} {\enquote {\bibinfo {title} {Effective master
  equations for two accelerated qubits},}\ }\href@noop {} {\bibfield  {journal}
  {\bibinfo  {journal} {Physical Review A}\ }\textbf {\bibinfo {volume}
  {107}},\ \bibinfo {pages} {012208} (\bibinfo {year} {2023})}\BibitemShut
  {NoStop}%
\bibitem [{\citenamefont {Kohler}, \citenamefont {Lehmann},\ and\ \citenamefont
  {H{\"a}nggi}(2005)}]{kohler2005driven}%
  \BibitemOpen
  \bibfield  {author} {\bibinfo {author} {\bibfnamefont {S.}~\bibnamefont
  {Kohler}}, \bibinfo {author} {\bibfnamefont {J.}~\bibnamefont {Lehmann}}, \
  and\ \bibinfo {author} {\bibfnamefont {P.}~\bibnamefont {H{\"a}nggi}},\
  }\bibfield  {title} {\enquote {\bibinfo {title} {Driven quantum transport on
  the nanoscale},}\ }\href@noop {} {\bibfield  {journal} {\bibinfo  {journal}
  {Physics Reports}\ }\textbf {\bibinfo {volume} {406}},\ \bibinfo {pages}
  {379--443} (\bibinfo {year} {2005})}\BibitemShut {NoStop}%
\bibitem [{\citenamefont {Magazz{\`u}}, \citenamefont {Denisov},\ and\
  \citenamefont {H{\"a}nggi}(2017)}]{magazzu2017asymptotic}%
  \BibitemOpen
  \bibfield  {author} {\bibinfo {author} {\bibfnamefont {L.}~\bibnamefont
  {Magazz{\`u}}}, \bibinfo {author} {\bibfnamefont {S.}~\bibnamefont
  {Denisov}}, \ and\ \bibinfo {author} {\bibfnamefont {P.}~\bibnamefont
  {H{\"a}nggi}},\ }\bibfield  {title} {\enquote {\bibinfo {title} {Asymptotic
  floquet states of non-markovian systems},}\ }\href@noop {} {\bibfield
  {journal} {\bibinfo  {journal} {Physical Review A}\ }\textbf {\bibinfo
  {volume} {96}},\ \bibinfo {pages} {042103} (\bibinfo {year}
  {2017})}\BibitemShut {NoStop}%
\bibitem [{\citenamefont {Ochoa}(2022)}]{ochoa2022}%
  \BibitemOpen
  \bibfield  {author} {\bibinfo {author} {\bibfnamefont {M.~A.}\ \bibnamefont
  {Ochoa}},\ }\bibfield  {title} {\enquote {\bibinfo {title} {Quantum
  thermodynamics of periodically driven polaritonic systems},}\ }\href@noop {}
  {\bibfield  {journal} {\bibinfo  {journal} {Physical Review E}\ }\textbf
  {\bibinfo {volume} {106}},\ \bibinfo {pages} {064113} (\bibinfo {year}
  {2022})}\BibitemShut {NoStop}%
\bibitem [{\citenamefont {De~Vega}\ and\ \citenamefont
  {Alonso}(2017)}]{de2017dynamics}%
  \BibitemOpen
  \bibfield  {author} {\bibinfo {author} {\bibfnamefont {I.}~\bibnamefont
  {De~Vega}}\ and\ \bibinfo {author} {\bibfnamefont {D.}~\bibnamefont
  {Alonso}},\ }\bibfield  {title} {\enquote {\bibinfo {title} {Dynamics of
  non-markovian open quantum systems},}\ }\href@noop {} {\bibfield  {journal}
  {\bibinfo  {journal} {Reviews of Modern Physics}\ }\textbf {\bibinfo {volume}
  {89}},\ \bibinfo {pages} {015001} (\bibinfo {year} {2017})}\BibitemShut
  {NoStop}%
\bibitem [{\citenamefont {Barchielli}\ and\ \citenamefont
  {Pellegrini}(2010)}]{barchielli2010jump}%
  \BibitemOpen
  \bibfield  {author} {\bibinfo {author} {\bibfnamefont {A.}~\bibnamefont
  {Barchielli}}\ and\ \bibinfo {author} {\bibfnamefont {C.}~\bibnamefont
  {Pellegrini}},\ }\bibfield  {title} {\enquote {\bibinfo {title}
  {Jump-diffusion unravelling of a non-markovian generalized lindblad master
  equation},}\ }\href@noop {} {\bibfield  {journal} {\bibinfo  {journal}
  {Journal of mathematical physics}\ }\textbf {\bibinfo {volume} {51}}
  (\bibinfo {year} {2010})}\BibitemShut {NoStop}%
\bibitem [{\citenamefont {Kitajima}, \citenamefont {Ban},\ and\ \citenamefont
  {Shibata}(2017)}]{kitajima2017expansion}%
  \BibitemOpen
  \bibfield  {author} {\bibinfo {author} {\bibfnamefont {S.}~\bibnamefont
  {Kitajima}}, \bibinfo {author} {\bibfnamefont {M.}~\bibnamefont {Ban}}, \
  and\ \bibinfo {author} {\bibfnamefont {F.}~\bibnamefont {Shibata}},\
  }\bibfield  {title} {\enquote {\bibinfo {title} {Expansion formulas for
  quantum master equations including initial correlation},}\ }\href@noop {}
  {\bibfield  {journal} {\bibinfo  {journal} {Journal of Physics A:
  Mathematical and Theoretical}\ }\textbf {\bibinfo {volume} {50}},\ \bibinfo
  {pages} {125303} (\bibinfo {year} {2017})}\BibitemShut {NoStop}%
\bibitem [{\citenamefont {Remy}(2018)}]{remy2018liouville}%
  \BibitemOpen
  \bibfield  {author} {\bibinfo {author} {\bibfnamefont {G.}~\bibnamefont
  {Remy}},\ }\bibfield  {title} {\enquote {\bibinfo {title} {Liouville quantum
  gravity on the annulus},}\ }\href@noop {} {\bibfield  {journal} {\bibinfo
  {journal} {Journal of Mathematical Physics}\ }\textbf {\bibinfo {volume}
  {59}} (\bibinfo {year} {2018})}\BibitemShut {NoStop}%
\bibitem [{\citenamefont {Fan}\ and\ \citenamefont
  {Tu}(2026)}]{fan2026semiclassical}%
  \BibitemOpen
  \bibfield  {author} {\bibinfo {author} {\bibfnamefont {Y.}~\bibnamefont
  {Fan}}\ and\ \bibinfo {author} {\bibfnamefont {Z.}~\bibnamefont {Tu}},\
  }\bibfield  {title} {\enquote {\bibinfo {title} {The semiclassical limit of
  unit-area quantum disks},}\ }\href@noop {} {\bibfield  {journal} {\bibinfo
  {journal} {arXiv preprint arXiv:2610.02436}\ } (\bibinfo {year}
  {2026})}\BibitemShut {NoStop}%
\bibitem [{\citenamefont {Folland}(1999)}]{folland}%
  \BibitemOpen
  \bibfield  {author} {\bibinfo {author} {\bibfnamefont {G.~B.}\ \bibnamefont
  {Folland}},\ }\href@noop {} {\emph {\bibinfo {title} {Real analysis: modern
  techniques and their applications}}}\ (\bibinfo  {publisher} {John Wiley \&
  Sons},\ \bibinfo {year} {1999})\BibitemShut {NoStop}%
\bibitem [{\citenamefont {Duistermaat}\ and\ \citenamefont
  {Kolk}(2010)}]{kolk}%
  \BibitemOpen
  \bibfield  {author} {\bibinfo {author} {\bibfnamefont {J.~J.}\ \bibnamefont
  {Duistermaat}}\ and\ \bibinfo {author} {\bibfnamefont {J.~A.}\ \bibnamefont
  {Kolk}},\ }\bibfield  {title} {\enquote {\bibinfo {title} {Distributions},}\
  }in\ \href@noop {} {\emph {\bibinfo {booktitle} {Distributions: Theory and
  Applications}}}\ (\bibinfo  {publisher} {Springer},\ \bibinfo {year} {2010})\
  pp.\ \bibinfo {pages} {33--44}\BibitemShut {NoStop}%
\bibitem [{\citenamefont {Bogachev}\ and\ \citenamefont
  {Smolyanov}(2020)}]{bogachev2020real}%
  \BibitemOpen
  \bibfield  {author} {\bibinfo {author} {\bibfnamefont {V.~I.}\ \bibnamefont
  {Bogachev}}\ and\ \bibinfo {author} {\bibfnamefont {O.~G.}\ \bibnamefont
  {Smolyanov}},\ }\href {\doibase 10.1007/978-3-030-38219-3} {\emph {\bibinfo
  {title} {Real and Functional Analysis}}},\ \bibinfo {series} {Moscow
  Lectures}, Vol.~\bibinfo {volume} {4}\ (\bibinfo  {publisher} {Springer},\
  \bibinfo {address} {Cham},\ \bibinfo {year} {2020})\BibitemShut {NoStop}%
\bibitem [{\citenamefont {Slav{\'\i}k}(2007)}]{slavik}%
  \BibitemOpen
  \bibfield  {author} {\bibinfo {author} {\bibfnamefont {A.}~\bibnamefont
  {Slav{\'\i}k}},\ }\href@noop {} {\emph {\bibinfo {title} {Product
  integration, its history and applications}}},\ Vol.~\bibinfo {volume} {29}\
  (\bibinfo  {publisher} {Matfyzpress Prague},\ \bibinfo {year}
  {2007})\BibitemShut {NoStop}%
\bibitem [{\citenamefont {Ochoa}(2024)}]{ochoa2024}%
  \BibitemOpen
  \bibfield  {author} {\bibinfo {author} {\bibfnamefont {M.~A.}\ \bibnamefont
  {Ochoa}},\ }\bibfield  {title} {\enquote {\bibinfo {title} {Lossy anharmonic
  polaritons under periodic driving},}\ }\href@noop {} {\bibfield  {journal}
  {\bibinfo  {journal} {Physical Review B}\ }\textbf {\bibinfo {volume}
  {110}},\ \bibinfo {pages} {155411} (\bibinfo {year} {2024})}\BibitemShut
  {NoStop}%
\end{thebibliography}%

\end{document}